\documentclass[11pt]{article}

\usepackage[margin=1in]{geometry}
\usepackage{amsmath,amssymb,bm}
\usepackage{microtype}
\usepackage{graphicx}
\usepackage[font=small]{caption}
\usepackage{xcolor}

\newcommand{\ket}[1]{\left|#1\right\rangle}
\newcommand{\bra}[1]{\left\langle#1\right|}

\begin{document}

\title{Angular Correlations from Explicit Magnetic-Substate Populations: The $E1$ $1$ $\rightarrow$ $0$ Sequence (Pedagogical Note)}

\author{
Christian Iliadis\\[1ex]
\small Department of Physics \& Astronomy,\\
\small University of North Carolina at Chapel Hill,\\
\small NC 27599-3255, USA\\[1ex]
\small Triangle Universities Nuclear Laboratory (TUNL),\\
\small Duke University, Durham, North Carolina 27708, USA
}
\date{\today}

\maketitle

\begin{abstract}
\noindent This brief note discusses $\gamma$-ray angular correlations for the simple sequence $J=1\rightarrow J_f=0$, restricting the treatment throughout to electric-dipole
($E1$) radiation.  Three mechanisms for preparing the resonance $J=1$ state are
considered: $\beta$ decay of an unpolarized parent, capture of a spin-zero
projectile by a spin-zero target through an $\ell=1$ partial wave, and nuclear
resonance fluorescence initiated by either an unpolarized or a linearly
polarized photon beam.  
The $\beta$ decay, particle capture, and unpolarized-photon cases
can be understood by summing the individual magnetic-substate correlations incoherently.  
The linearly polarized
case requires amplitudes rather than probabilities, because the $m=+1$ and
$m=-1$ resonance substates are populated coherently.  Starting from the photon-helicity states, it is explicitly shown that a
horizontally polarized beam prepares an $E1$ transition vector along the
horizontal polarization axis, and the corresponding angular correlation is
derived. The discussion emphasizes the physical
difference between an incoherent mixture and a coherent superposition while
avoiding the general angular-correlation formalism.
\end{abstract}

\section{Introduction}
A general treatment of nuclear angular correlations is given, for example,
in Ref.~\cite{BiedenharnRose1953}. The preparation of nuclear states by
$\beta$ decay and particle-induced reactions is discussed in Appendix~D of
Ref.~\cite{Iliadis2015}, while angular correlations following excitation by
unpolarized and linearly polarized photon beams are treated in
Ref.~\cite{IliadisFrimanGayer2021}.

The principal advantage of the general formalism is that suitable
combinations of angular-momentum coupling coefficients eliminate the need
to sum explicitly over magnetic substates, thereby making the calculation
of angular correlations tractable. This same feature, however, can obscure
the underlying physics. In particular, it is not always evident how the
excitation process establishes the magnetic-substate populations and
coherences that ultimately produce the observed anisotropy.

Here, a step-by-step derivation of the angular
correlations for the $E1$ decay $J=1\rightarrow J_f=0$ is presented.  Several
mechanisms for populating the $J=1$ state are considered and its magnetic substates are treated
explicitly. 
This approach makes transparent how unequal magnetic-substate populations produce alignment when substates with the same magnitude but opposite signs of $m$ are populated equally, and how coherence between populated substates introduces additional angular dependence.

\section{Conventions and normalization}
Consider the decay
\begin{equation}
  J=1 \longrightarrow J_f=0
\end{equation}
by emission of an $E1$ $\gamma$ ray.  The quantization axis is denoted by $x$.
The magnetic substates of the populated $J=1$ resonance are $m=-1,0,+1$, while the final
state has $m_f=0$.

The angular distribution $W$ is normalized according to
\begin{equation}
  \frac{1}{4\pi}\int W(\theta,\phi)\,d\Omega=1.
  \label{eq:normalization}
\end{equation}
Consequently, an isotropic distribution is represented by $W=1$.  The
probability for emission into the solid-angle element $d\Omega$ is
$W(\theta,\phi)d\Omega/(4\pi)$.

For a specified initial magnetic substate, the normalized
E1 angular distributions are~\cite{Jackson1999}
\begin{align}
  W_{0\rightarrow0}(\theta)
    &=\frac{3}{2}\sin^2\theta,
    \label{eq:m0pattern}\\
  W_{\pm1\rightarrow0}(\theta)
    &=\frac{3}{4}\left(1+\cos^2\theta\right).
    \label{eq:mpmpattern}
\end{align}
Here $\theta$ is the angle between the emitted photon and the quantization axis, which in the beam-induced examples below is the incident beam direction.\footnote{The angle $\phi$ will be defined in Section~\ref{sec:pol}.} 
Equation (3) is the familiar dipole pattern: the intensity
vanishes along the quantization axis and is maximal at
$\theta=90^\circ$. It corresponds to a linearly oscillating
electric dipole along the $x$ axis. In contrast, the
$m=\pm1$ substates correspond to two perpendicular dipoles
in the $y$-$z$ plane, oscillating with a relative phase
of $\pm90^\circ$, and thus rotating in opposite directions \cite{Jackson1999}.
Both substates give the same angular distribution,
Eq.~(4), with the intensity strongest along the
quantization axis and smaller at $\theta=90^\circ$.

If the $J=1$ substates form an incoherent statistical mixture with population
probabilities $p(m)$, the angular correlation is
\begin{equation}
  W(\theta)=\sum_m p(m)W_{m\rightarrow0}(\theta).
  \label{eq:incoherent-sum}
\end{equation}
This expression adds probabilities, not amplitudes, and therefore applies
only when no fixed relative phase exists between the populated substates.

\section{Equal incoherent population: $\beta$ decay}
\begin{figure}[htbp]
  \centering
  \includegraphics[width=0.6\textwidth]{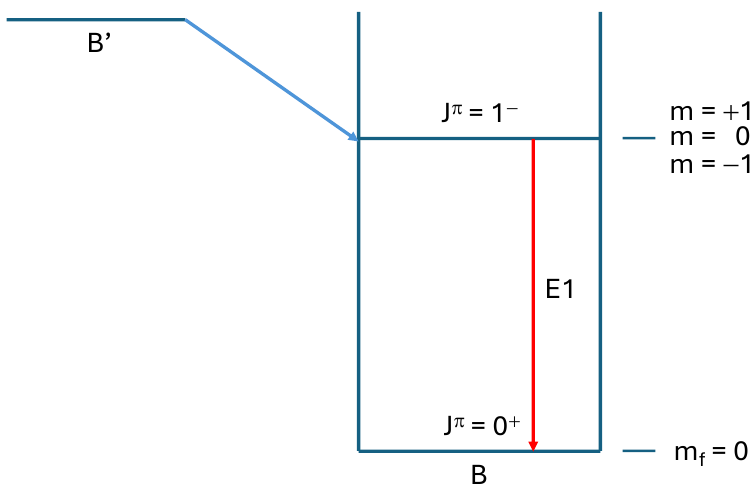}
  \caption{Level scheme for a $\beta$ decay of parent nucleus $B'$ to an excited level in nucleus $B$. The magnetic substates of the populated $J=1$ resonance are $m=-1,0,+1$, while the final state has $m_f=0$.}
  \label{fig:beta}
\end{figure}

Consider an unpolarized parent nucleus that $\beta$ decays to the $J=1$ level. See Fig.~\ref{fig:beta}.
If the $\beta$-particle direction and spin are not observed, no spatial direction
is selected.  Rotational symmetry then requires equal populations of the
three magnetic substates:
\begin{equation}
  p(-1)=p(0)=p(+1)=\frac{1}{3}.
\end{equation}
Using Eq.~\eqref{eq:incoherent-sum},
\begin{align}
 W(\theta)
 &=\frac{1}{3}\frac{3}{4}(1+\cos^2\theta)
  +\frac{1}{3}\frac{3}{2}\sin^2\theta
  +\frac{1}{3}\frac{3}{4}(1+\cos^2\theta)\\
 &=\frac{1}{2}(1+\cos^2\theta)+\frac{1}{2}\sin^2\theta\\
 &=1.
\end{align}
The emitted $\gamma$ rays are therefore isotropic.  This result is frequently
used when radioactive sources are employed to test the directional response
of a detector arrangement.

\section{Population of $m=0$: spin-zero capture}
\begin{figure}[htbp]
  \centering
  \includegraphics[width=0.6\textwidth]{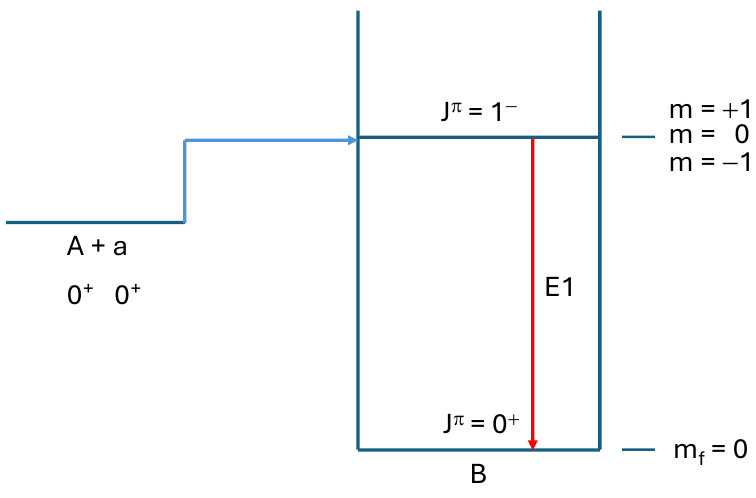}
  \caption{Level scheme for the resonant capture of particle $a$ by the target $A$ to an excited level in nucleus $B$. See also caption to Fig.~\ref{fig:beta}.}
  \label{fig:particle}
\end{figure}

\begin{figure}[htbp]
  \centering
  \includegraphics[width=0.5\textwidth]{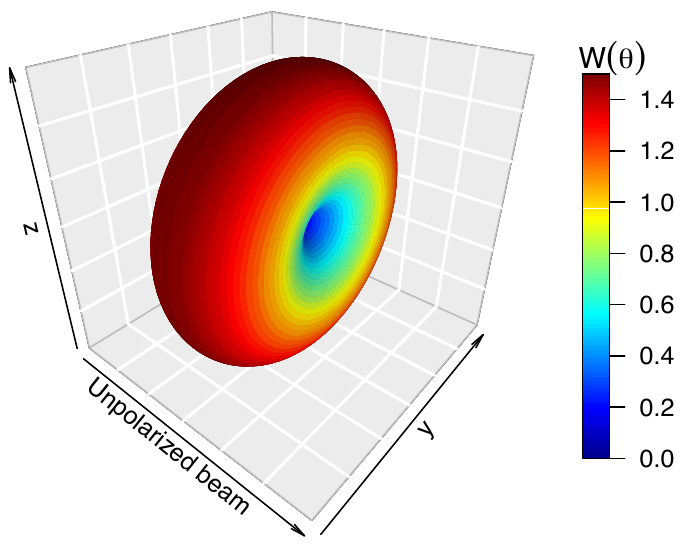}
\caption{Angular-correlation pattern for the $E1$ sequence
$1\rightarrow0$ when the resonance is populated through
$\ell=1$ capture of a spin-zero projectile by a spin-zero target. The
incident beam is assumed to be unpolarized and moves along the $x$ axis. The target is located at the center of the emission pattern, which
is given by Eq.~\eqref{eq:pattern}. The angle $\theta$ is between the directions of the incident beam and the emitted photon.}
\label{fig:part}
\end{figure}

Consider the reaction
\begin{equation}
  A(0^+)+a(0^+)+(\ell=1)~\longrightarrow ~B(J=1).
\end{equation}
See Fig.~\ref{fig:particle}. The incident beam as the $x$ axis.  The plane wave describing the
incident relative motion contains only partial waves with $m_\ell=0$ with
respect to this axis.  Since the target and projectile both have spin zero,
\begin{equation}
  m=m_A+m_a+m_\ell=0.
\end{equation}
Only the $m=0$ resonance substate is populated.  Therefore,
\begin{equation}\label{eq:pattern}
  W(\theta)=\frac{3}{2}\sin^2\theta
           =1-P_2(\cos\theta).
\end{equation}
The emission pattern is visually depicted in Fig.~\ref{fig:part}. We say that the resonance is ``aligned": its magnetic substates are not populated equally. It is not ``oriented", because there is no asymmetry between positive and negative values of $m$.

A more general treatment of angular correlations following particle-induced
reactions is given in Appendix~D of Ref.~\cite{Iliadis2015}.

\section{Nuclear resonance fluorescence with an unpolarized photon beam}
\begin{figure}[htbp]
  \centering
  \includegraphics[width=0.35\textwidth]{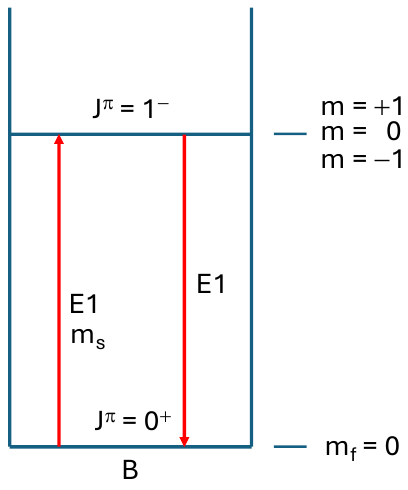}
  \caption{Level scheme for an NRF measurement. The quantity $m_s$ is the helicity of the incident photon. See also caption to Fig.~\ref{fig:beta}.}
  \label{fig:photon}
\end{figure}

The level scheme is depicted in Fig.~\ref{fig:photon}. The incident photon-beam direction is chosen as the quantization axis $x$.
A photon has intrinsic spin $s=1$.  Its helicity, denoted here by $m_s$, is
the projection of its intrinsic spin onto its direction of linear momentum.
Since the photon propagates along the quantization axis in the present
coordinate system, its helicity is also the spin projection onto the $x$ axis:
\begin{equation}
  m_s=\frac{\bm S\cdot\bm{\hat x}}{\hbar}.
\end{equation}
Although a spin-one particle could in general have the three spin projections
$m_s=-1,0,+1$, a real photon is transverse and therefore has only the two
helicities
\begin{equation}
  m_s=+1,\qquad m_s=-1.
\end{equation}
These two helicity states correspond to the two opposite circular
polarizations.

For $E1$ absorption from a $J=0$ ground state, conservation of angular-momentum
projection gives
\begin{equation}
  m=m_s.
\end{equation}
Thus, absorption of an $m_s=+1$ photon populates the $m=+1$ resonance
substate, while absorption of an $m_s=-1$ photon populates the $m=-1$
resonance substate.  The $m=0$ resonance substate is not populated.

\begin{figure}[htbp]
  \centering
  \includegraphics[width=1\textwidth]{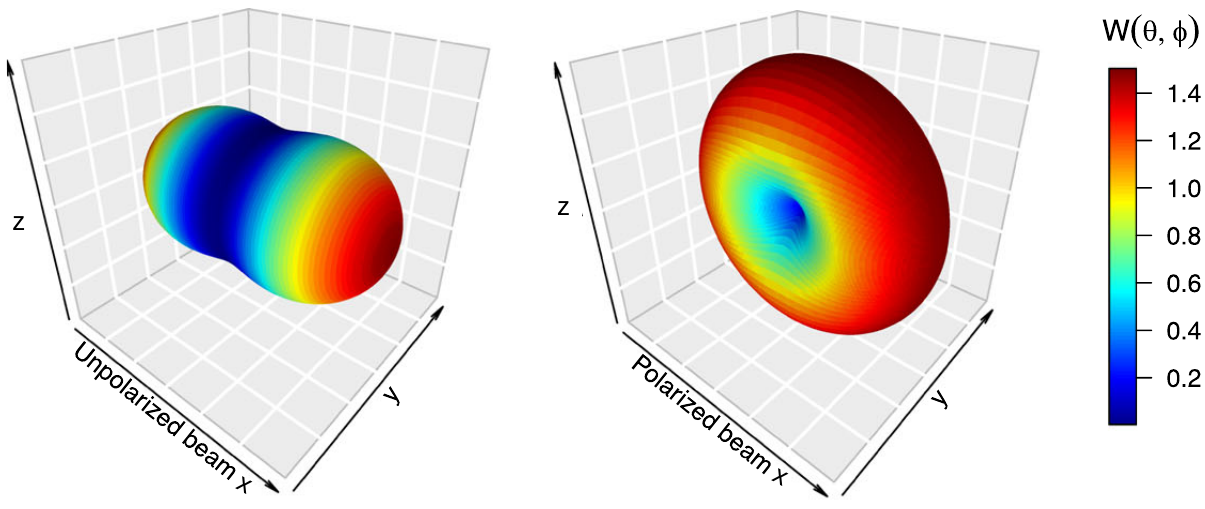}
  \caption{Angular-correlation patterns for the $E1$ sequence
$0\rightarrow1\rightarrow0$. Left: an unpolarized incident photon beam.
Right: a linearly polarized incident photon beam with its electric-field
vector along the horizontal $y$ axis. The photon beams move along the $x$ axis and the samples are located at
the center of the emission patterns, which are given by Eqs.~(\ref{eq:unpolarized-nrf}) and (\ref{eq:polarized-final}) for the left and right panels, respectively.
The angle $\theta$ is between the
directions of the incident beam ($x$) and the emitted photon (polar angle). The
angle $\phi$ is between the vertical ($z$) direction and the projection of
the emitted-photon direction onto the $y$-$z$ plane (azimuthal angle).
Adapted from Ref.~\cite{IliadisFrimanGayer2021}.}
  \label{fig:angCor}
\end{figure}

An unpolarized photon beam is an equal incoherent mixture of the two
helicities.  There is no fixed phase relationship between the $m_s=+1$ and
$m_s=-1$ photon states.  Absorption therefore produces an equal incoherent
mixture of the $m=+1$ and $m=-1$ resonance substates:
\begin{equation}
  p(+1)=p(-1)=\frac{1}{2},\qquad p(0)=0.
\end{equation}
The two substate angular distributions must consequently be added as
probabilities:
\begin{align}
  W_{\mathrm{unpol}}(\theta)
  &=\frac{1}{2}W_{+1\rightarrow0}(\theta)
   +\frac{1}{2}W_{-1\rightarrow0}(\theta)\\
  &=\frac{3}{4}\left(1+\cos^2\theta\right)\\
  &=1+\frac{1}{2}P_2(\cos\theta).
  \label{eq:unpolarized-nrf}
\end{align}
The distribution is cylindrically symmetric about the incident beam axis.
For example, $W(0)=W(\pi)=3/2$, whereas $W(\pi/2)=3/4$. See the left panel of Fig.~\ref{fig:angCor}.

\section{Nuclear resonance fluorescence with a linearly polarized beam}\label{sec:pol}
\subsection{Coherent preparation of the resonance}
Both an unpolarized photon beam and a linearly polarized photon beam contain
equal contributions from the two helicities $m_s=+1$ and $m_s=-1$.  The
key difference is that an unpolarized beam is an incoherent mixture of these
helicities, whereas a linearly polarized photon is a {\it coherent superposition
with a fixed relative phase}.

The coordinate system is chosen as
\[
\begin{aligned}
  x &: \text{incident beam direction},\\
  y &: \text{horizontal polarization direction},\\
  z &: \text{vertical direction}.
\end{aligned}
\]
The azimuthal angle $\phi$ is between the vertical ($z$) direction and the
projection of the emitted-photon direction onto the $y$-$z$ plane, so that
$\phi=0$ is vertical and $\phi=\pi/2$ is horizontal.  At HI$\gamma$S, the
electric-field vector of the incident beam is horizontal. In our phase convention, a horizontally polarized photon is
\begin{equation}
  \ket{\gamma_H}
  =\frac{1}{\sqrt{2}}
   \left(\ket{m_s=+1}+\ket{m_s=-1}\right).
  \label{eq:horizontal-photon}
\end{equation}
Changing the relative plus sign to a minus sign rotates the linear
polarization direction by $90^\circ$, giving vertical polarization in this
convention.

Conservation of angular-momentum projection gives
\begin{equation}
  m_s=+1\longrightarrow m=+1,
  \qquad
  m_s=-1\longrightarrow m=-1.
\end{equation}
The two helicity components are absorbed with equal amplitudes in the
$0\rightarrow1$ $E1$ transition.  Because they have a fixed relative phase,
the resonance is prepared in the coherent state
\begin{equation}
  \ket{\psi_{\mathrm{res}}}
  =\frac{1}{\sqrt{2}}
   \left(
     \ket{1,+1}+\ket{1,-1}
   \right).
  \label{eq:resonance-state}
\end{equation}
Thus, the $m=+1$ and $m=-1$ substates have the same populations as in the
unpolarized-beam case.  The essential difference is that they now have a
fixed relative phase and must be combined as amplitudes rather than as
probabilities.  This coherence is responsible for the azimuthal dependence
of the emitted radiation.

\subsection{The $E1$ transition vector}
The electric-dipole operator $\bm D$ is a spherical tensor operator of rank
one, with components
\begin{equation}
  D_{-1},\qquad D_0,\qquad D_{+1}.
\end{equation}
The index $q$ labels the projection associated with a spherical tensor
component.  In general, a tensor operator of rank $L$ has components
\begin{equation}
  q=-L,-L+1,\ldots,+L.
\end{equation}
Thus, an $E2$ operator, which has rank two, would have the five components
$q=-2,-1,0,+1,+2$.  In the present discussion, only $E1$
radiation is considered, for which $L=1$ and $q=-1,0,+1$.

The components of the transition vector connecting the coherent resonance
state to the final ground state are
\begin{equation}
  T_{if,q}=\bra{0,0}D_q\ket{\psi_{\mathrm{res}}}.
  \label{eq:Tq-definition}
\end{equation}
For a spherical tensor component $D_q$, the magnetic-substate selection rule
is
\begin{equation}
  m_f=m+q.
  \label{eq:q-selection}
\end{equation}
Since $m_f=0$, the populated substate $m=+1$ requires $q=-1$, while
$m=-1$ requires $q=+1$.  The $q=0$ component cannot connect either populated
substate to the final state.  Notice that $q$ refers to the nuclear
multipole operator relative to the fixed $x$ axis; it is not the helicity of
the emitted photon.  (Photon helicity is defined relative to the photon’s own
direction of motion and remains $m_s=\pm1$, including for $E2$ radiation.)

Inserting Eq.~\eqref{eq:resonance-state} into
Eq.~\eqref{eq:Tq-definition} gives
\begin{align}
  T_{if,-1}
    &=\frac{1}{\sqrt{2}}\bra{0,0}D_{-1}\ket{1,+1},\\
  T_{if,+1}
    &=\frac{1}{\sqrt{2}}\bra{0,0}D_{+1}\ket{1,-1},\\
  T_{if,0}&=0.
  \label{eq:T-components-before-WE}
\end{align}
The Wigner--Eckart theorem gives
\begin{equation}
 \bra{0,0}D_q\ket{1,m}
 =
 \begin{pmatrix}
  0&1&1\\
  0&q&m
 \end{pmatrix}
 \langle0\lVert D\rVert1\rangle.
 \label{eq:WE}
\end{equation}
The two relevant $3j$ symbols are
\begin{equation}
 \begin{pmatrix}0&1&1\\0&-1&+1\end{pmatrix}
 =
 \begin{pmatrix}0&1&1\\0&+1&-1\end{pmatrix}
 =\frac{1}{\sqrt{3}}.
\end{equation}

\noindent Therefore,
\begin{equation}
  T_{if,-1}=T_{if,+1},\qquad T_{if,0}=0.
  \label{eq:relative-T-components}
\end{equation}

\noindent The spherical components
($T_{if,-1},T_{if,0},T_{if,+1}$) and Cartesian components
($T_{if,x},T_{if,y},T_{if,z}$) of the transition vector are related, for
the present choice of the $x$ quantization axis, by
\begin{equation}
  T_{if,x}=T_{if,0},\qquad
  T_{if,y}=i\frac{T_{if,-1}+T_{if,+1}}{\sqrt{2}},\qquad
  T_{if,z}=\frac{T_{if,+1}-T_{if,-1}}{\sqrt{2}}.
\end{equation}
Using Eq.~\eqref{eq:relative-T-components},
\begin{equation}
  T_{if,x}=0,
  \qquad
  T_{if,y}=i\sqrt{2}\,T_{if,+1},
  \qquad
  T_{if,z}=0.
\end{equation}
The factor $i$ is a common overall phase and has no observable consequence.
After dropping this phase, the transition vector is a real vector with only a
$y$ component:
\begin{equation}
  {\bm T_{if}\parallel\bm{\hat y}.}
  \label{eq:T-parallel-y}
\end{equation}
The direction of $\bm T_{if}$ identifies the axis of the radiating $E1$
transition; it is not the direction in which the photon is emitted.  The
emission probability in a given direction is determined by the component of
$\bm T_{if}$ transverse to that direction, as shown in the next section.
Furthermore, $\bm T_{if}$ is a transition matrix element and does not imply
that the resonance has a permanent electric-dipole moment.

\subsection{Angular correlation}
Let $\bm{\hat n}$ denote the direction of the emitted photon, and let $\alpha$
be the angle between $\bm{\hat n}$ and the horizontal polarization axis
$\bm{\hat y}$.  Since $\bm T_{if}\parallel\bm{\hat y}$, the
angle between the emitted-photon direction and the transition vector
$\bm T_{if}$ is also given by $\alpha$.

Electromagnetic radiation is transverse, so only the component of the
transition vector perpendicular to $\bm{\hat n}$ contributes to emission in
that direction:
\begin{equation}
  \bm T_{if,\perp}
  =\bm T_{if}-(\bm T_{if}\cdot\bm{\hat n})\bm{\hat n}.
\end{equation}
Since
\begin{equation}
  \bm T_{if}\cdot\bm{\hat n}
  =\left|\bm T_{if}\right|\cos\alpha,
\end{equation}
the intensity in the direction $\bm{\hat n}$ is
\begin{align}
  I(\alpha)
  &\propto \left|\bm T_{if,\perp}\right|^2\\
  &=\left|\bm T_{if}\right|^2
    -\left|\bm T_{if}\right|^2\cos^2\alpha\\
  &=\left|\bm T_{if}\right|^2\sin^2\alpha.
\end{align}
Therefore,
\begin{equation}
  I(\alpha)\propto\sin^2\alpha.
  \label{eq:dipole-alpha}
\end{equation}
The radiation vanishes along the horizontal polarization axis
($\alpha=0$ or $\pi$) and is maximal in directions perpendicular to that
axis ($\alpha=\pi/2$).

With our angular convention, the emitted-photon direction is
\begin{equation}
 \bm{\hat n}
 =\cos\theta\,\bm{\hat x}
 +\sin\theta\sin\phi\,\bm{\hat y} 
 +\sin\theta\cos\phi\,\bm{\hat z}.
\end{equation}
Consequently,
\begin{equation}
  \cos\alpha
  =\bm{\hat n}\cdot\bm{\hat y}
  =\sin\theta\sin\phi,
\end{equation}
and
\begin{equation}
  \sin^2\alpha
  =1-\sin^2\theta\sin^2\phi.
\end{equation}

The spherical average of $\sin^2\alpha$ is $2/3$.  Imposing the normalization
condition in Eq.~\eqref{eq:normalization} gives the angular correlation
\begin{align}
 W_H(\theta,\phi)
 &=\frac{3}{2}\left(1-\sin^2\theta\sin^2\phi\right)\\
 &=\frac{3}{4}\left[
     1+\cos^2\theta+\sin^2\theta\cos(2\phi)
   \right].
 \label{eq:polarized-final}
\end{align}
At $\theta=\pi/2$, the correlation is maximal in the vertical direction
($\phi=0$) and vanishes along the horizontal polarization direction
($\phi=\pi/2$).

The general formalism for direction--direction and
linear-polarization--direction correlations in photon-scattering experiments
is presented in Ref.~\cite{IliadisFrimanGayer2021}.

\section{Coherence as the essential distinction}
The unpolarized and linearly polarized photon beams both produce equal
populations of the $m=+1$ and $m=-1$ resonance substates.  Nevertheless, the
resulting angular correlations are different.  For the unpolarized beam,
there is no fixed phase relationship between the two substates, and their
contributions are added as probabilities.  This gives the cylindrically
symmetric angular correlation in Eq.~\eqref{eq:unpolarized-nrf}.

For the linearly polarized beam, the two substates form the coherent
superposition given in Eq.~\eqref{eq:resonance-state}.  Their relative phase
is fixed, so the corresponding transition amplitudes must be combined before
the intensity is calculated.  The resulting interference identifies the
transverse polarization axis and produces the $\cos(2\phi)$ term in
Eq.~\eqref{eq:polarized-final}.

Thus, equal magnetic-substate populations do not completely specify the
prepared nuclear state.  One must also know whether coherence exists between
the populated substates.  An incoherent sum of substate probabilities is
sufficient for an unpolarized photon beam, whereas the linearly polarized
case must be treated at the amplitude level.

\section*{Acknowledgments}
This work was supported in part by the DOE, Office of Science, Office of Nuclear Physics, under grants DE-FG02-97ER41041 (UNC) and DE-FG02-97ER41033 (TUNL).

\end{document}